\documentclass{llncs}
\usepackage{cmap}
\usepackage[T1]{fontenc}
\usepackage{lmodern}
\usepackage{graphicx}
\usepackage{booktabs}
\usepackage{tabularx}
\usepackage{array}
\usepackage{url}
\usepackage{xcolor}

\graphicspath{{figures/}}
\newcolumntype{Y}{>{\raggedright\arraybackslash}X}
\begin{document}

\title{Towards Model-Ready AI for Apple Shelf-Life Estimation:\\
A Fruit-Proximal Sensing Framework}
\titlerunning{Towards Model-Ready Apple Shelf-Life AI}

\author{\mbox{Pascal Nsunba}\inst{1,3}\orcidID{0009-0005-7995-5487} \and
\mbox{Jean Frederic Isingizwe Nturambirwe}\inst{2}\orcidID{0000-0002-1794-7343}\thanks{Corresponding author.} \and
\mbox{Clement Nyirenda}\inst{1,2}\orcidID{0000-0002-4181-0478}}
\authorrunning{P. Nsunba et al.}
\institute{Department of Computer Science, University of the Western Cape,\\
Robert Sobukwe Rd, Bellville, Cape Town, 7535, South Africa\\
\email{3963848@myuwc.ac.za} \and
eResearch Office, University of the Western Cape,\\
Robert Sobukwe Rd, Bellville, Cape Town, 7535, South Africa\\
\email{fisingizwe@uwc.ac.za, cnyirenda@uwc.ac.za} \and
African-German Centre for Sustainable and Resilient Food Systems and Applied\\
Agricultural and Food Data Science (UKUDLA), University of the Western Cape,\\
Cape Town, South Africa}

\maketitle
\pagestyle{empty}
\thispagestyle{empty}

\begin{abstract}
Reliable apple-shelf-life AI requires exposure histories linked to defined
biological outcomes. This paper presents a serviceable, three-dimensional
printed smart apple and a framework for preparing fruit-proximal measurements
for predictive evaluation. The device combines environmental and inertial
sensing, timestamped local storage, and intermittently connected data transfer.
A farm-to-packhouse trial recorded 470 BME280, 468 BME680, and 466 inertial
observations across a nominal 79-minute journey without gaps exceeding 60~s.
Cold-storage analyses include a 10.8-hour Device~1 cooling segment, a continuous
24.8-hour Pi1 record, and a duty-cycled 15.1-hour Pi2 record with 27.3--27.5\%
observed-interval coverage. These records quantify acquisition performance and
channel-specific environmental responses. A six-point model-readiness gate
specifies outcome definition, exposure linkage, temporal integrity, independent
units, technical quality, and group-level validation. Firmness provides the
quantitative endpoint for the proposed remaining-life workflow, with
cultivar- and protocol-specific acceptance criteria. The empirical contribution
is deployment and data-quality evidence; linked biological prediction is the
next evaluation stage. The framework provides a reproducible route from field
sensing to grouped comparison against static and temperature-only baselines.

\end{abstract}

\section{Introduction}

Fresh apples remain biologically active after harvest. Respiration,
transpiration, ripening, senescence, mechanical injury, and microbial activity
continue throughout handling, transport, and storage. The rate of quality loss
depends on the magnitude, duration, and sequence of exposures rather than on a
single measurement at dispatch or arrival. Temperature and relative humidity
affect physiological deterioration and water loss, while impact and vibration
can initiate bruising whose visible consequences emerge later
\cite{onwude2020recent,vanzeebroeck2007impact}. Consequently, consignment-level
assessment benefits from combining nominal storage settings with the magnitude,
duration, and sequence of actual exposures.

Connected sensing offers a way to retain this exposure history. However, most
cold-chain measurements describe the air at a wall, vehicle, or room-level
location. Fruit within a bin, crate, or pallet may experience a different
microclimate and a distinct mechanical trajectory. Real-time monitoring literature identifies temperature and humidity as the
dominant measurements and documents uneven coverage across commodities and
supply-chain stages \cite{dacosta2023monitoring}. For artificial-intelligence
(AI) modelling, these records need calibration, deployment context, an explicit
biological outcome, and evaluation at the relevant independent unit.

This study builds on the cold-store data-collection and querying research of
Nsunba et al.\ \cite{11060485}, which used the Actor Model to coordinate sensor
requests, payload decoding, MongoDB storage and querying. The present paper
extends this research direction through an apple-shaped instrument,
fruit-proximal transport and storage evaluation, and readiness requirements
for linking environmental histories to biological outcomes.

This paper investigates that boundary through a ``smart apple'': a
three-dimensional (3D)-printed, apple-shaped sensing platform intended to travel
with commercial apples. It combines environmental and inertial sensing with an
embedded computer, local persistence, and opportunistic remote transfer. The
research question is:

\begin{quote}
How can a fruit-proximal IoT platform be designed and evaluated so that its
field exposure records constitute model-ready evidence for defensible
apple-shelf-life AI?
\end{quote}

Embedded systems provide the instrument, post-harvest science defines the
outcome, data engineering preserves exposure provenance, and machine-learning
methodology specifies the evaluation unit. Enclosure response, deployment
context, and biological sampling therefore jointly determine model readiness.

The contributions are an implemented sensing architecture, reproducible
transport and storage evidence, a six-point model-readiness gate, and a grouped
evaluation protocol. The field records establish operational feasibility and
identify calibration and continuity requirements for prediction with linked
real-apple observations.

\section{Background and Research Gap}

\subsection{Post-Harvest Quality and Fruit-Shaped Sensing}

Quality includes firmness, colour, soluble solids, acidity, mass loss, bruising,
decay and sensory acceptability. The acceptance threshold depends on cultivar,
intended use and stakeholder. Remaining shelf life is the interval before a
declared endpoint is reached under stated future conditions. Temperature affects
deterioration rates, humidity affects water loss, and mechanical exposure can
initiate damage. Impact interpretation also depends on fruit maturity,
firmness, contact geometry and surface \cite{vanzeebroeck2007impact}.

IoT combines sensing, communication and analytics \cite{pal2020smart}.
Local persistence retains the scientific record through intermittent
connectivity. Instrumented spheres identify severe handling operations
\cite{zapp1990sphere}; Southern African smAvo/smaTo platforms extend this
approach with environmental, inertial and contextual measurements in
3D-printed fruit surrogates \cite{broekman2020smavo}.

Shape, mass, centre of gravity, shell material and thermal response determine
how a surrogate represents real fruit. These require controlled
characterisation. One device records its own trajectory and microenvironment;
multiple batches and journeys supply operational and biological replication.
Sampling density supplies temporal resolution. These roles guide both device
placement and the eventual predictive evaluation.

\subsection{Shelf-Life AI and Digital Twins}

Controlled studies show that apple quality and shelf life can be modelled from
storage conditions and measured quality attributes
\cite{cao2021royalgala,zhang2022applequality}. Machine learning can capture
nonlinear relationships, but its usefulness depends on the breadth and validity
of the underlying experimental data \cite{li2024machinelearning}. Digital twins
offer a bridge from sensed conditions to a dynamic representation of produce
quality \cite{defraeye2021digital}. Product-centred twins have been used to
quantify quality trade-offs in refrigerated fruit chains
\cite{shrivastava2022citrus}, and recent work combines sensor histories with
data-driven quality-loss models \cite{elashmawy2025coldchain,zou2025digitaltwin}.

The central research challenge is to establish a traceable path from
apple-shaped, field-deployed sensing to representative exposure histories and
apple-specific prediction. In this setting, adjacent sensor
rows share the same exposure history and outcome. Randomly distributing them
between training and test sets creates dependence and optimistic performance.
Blocked validation is preferred when data contain temporal, spatial, or
hierarchical structure \cite{roberts2017crossvalidation}; more broadly, data
leakage is a documented source of irreproducible claims in applied machine
learning \cite{kapoor2023leakage}. This paper treats readiness for inference as
an explicit research result.

\section{Interdisciplinary Research Design}

The study follows design-science logic: construct an artefact for an operational
problem, evaluate it in the intended environment, and use the findings to refine
its design \cite{hevner2004design}. The linked cycles are device construction,
field evaluation, and specification of predictive-data requirements.

\subsection{Requirements and Evidence Boundaries}

The functional requirements were a serviceable apple-shaped device, local
environmental and motion sensing, UTC timestamps, device identity, local
persistence and network-dependent transfer. Field evaluation examined recovery
and operation during handling, transport and cold storage.

Four evidence levels guide evaluation: manufacturability and assembly;
timestamped acquisition, persistence and recovery; controlled thermal and
mechanical representativeness against real apples; and predictive performance
on unseen biological or deployment groups. This paper evaluates the first two
levels and specifies the requirements for the latter two.

\subsection{Field-Deployment Design}
\label{sec:field-design}

Two operational stages were observed. During farm-to-packhouse transport, one
smart apple was positioned at the top centre of a commercial pallet and
travelled for approximately 79 minutes. A Wi-Fi modem in the vehicle supported
near-real-time transfer, while the device retained local records. This deployment
provided a focused, single-device evaluation of integration into routine
transport.

During storage in the single evaluated cold room, three devices were deployed:
one at a top-centre position and two at middle-centre positions, with periodic
battery replacement. The duty-cycled device, archived as Pi2, occupied a
middle-centre position. Device~1, Pi1 and Pi2 retain their archive identities
in the analysis. Their temperature histories describe the recorded storage
windows and operating configurations. The present evidence concerns one transport
journey and these storage windows. Biological model fitting
uses the separately supplied laboratory records in the next evaluation stage.

Normal operations continued around instrument insertion, checking and
retrieval. Each trace is interpreted within its recorded window, configuration
and available maintenance context.

\section{Smart Apple Artefact}

\subsection{Physical and Sensing Architecture}

A two-part 3D-printed enclosure holds environmental and inertial sensors,
a Raspberry Pi Zero 2 W, a battery and modular supports. Daily binary files
provide local persistence; a remote document database provides visibility when
connected. The nominal enclosure height is 97.5~mm and its profile radius is
48.65~mm. Joining lips and mounting bosses permit service access. Distributed
apertures support air exchange, with response lag, robustness and electronics
protection to be assessed together. Supports restrain the boards and battery
so that internal movement is controlled.

\begin{figure}[t]
\centering
\begin{minipage}{0.48\textwidth}
  \centering
  \parbox[c][6.3cm][c]{\linewidth}{\centering\includegraphics[width=\linewidth,height=6.3cm,keepaspectratio,trim=1210bp 610bp 938bp 654bp,clip]{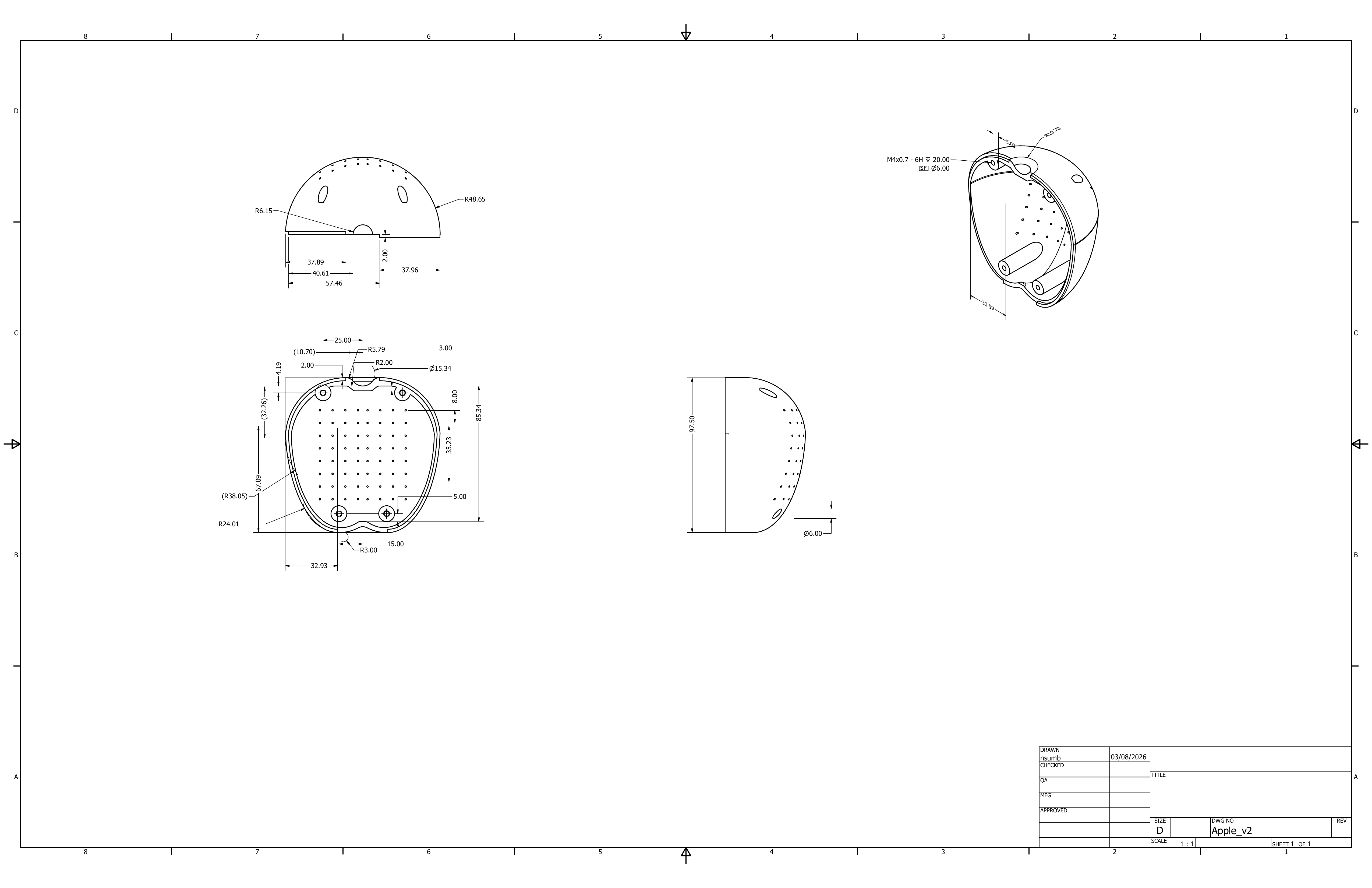}}\par
  \small (a) Dimensioned enclosure profile (mm)
\end{minipage}\hfill
\begin{minipage}{0.48\textwidth}
  \centering
  \parbox[c][6.3cm][c]{\linewidth}{\centering\includegraphics[width=\linewidth,height=4.3cm,keepaspectratio]{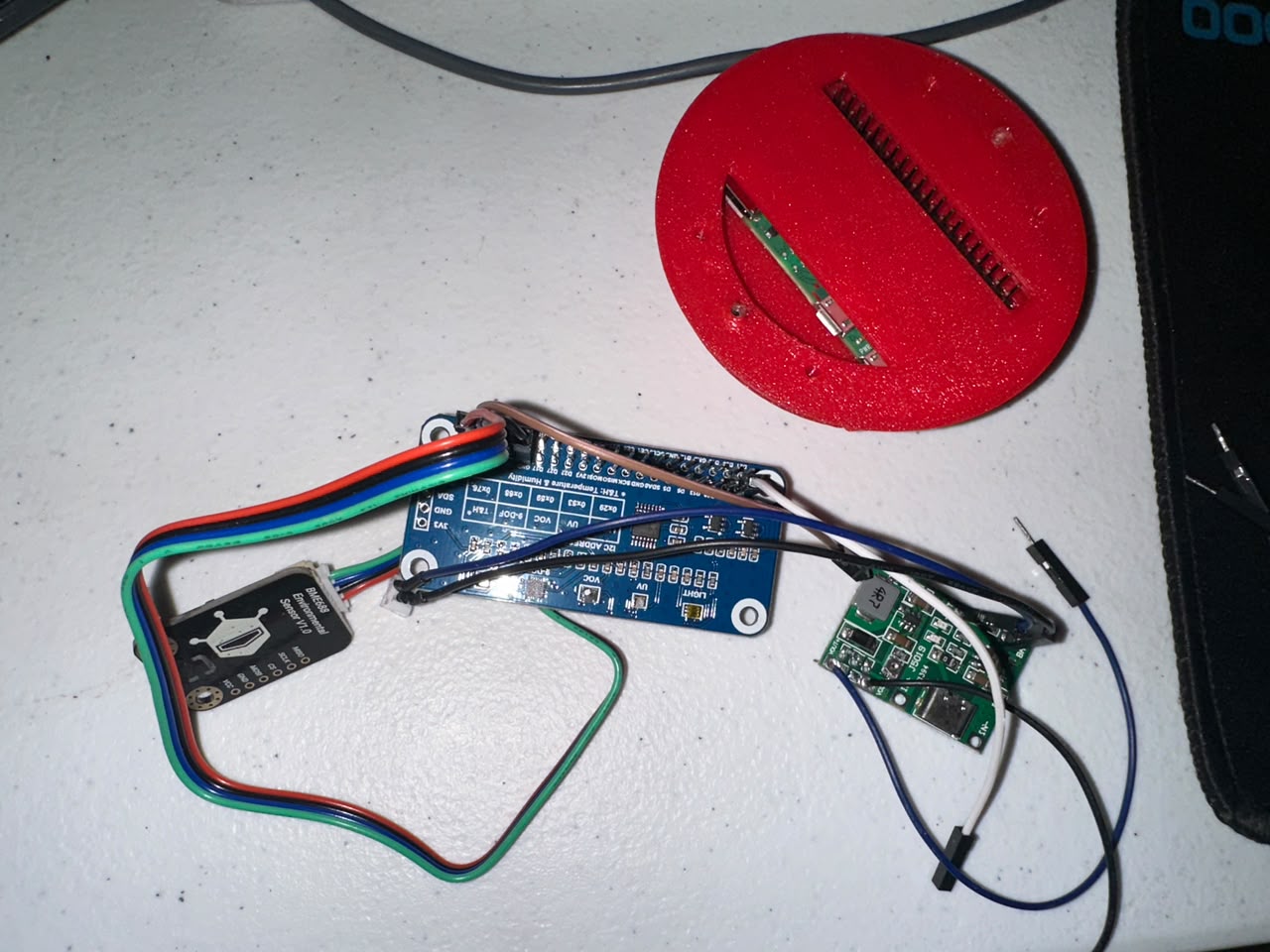}}\par
  \small (b) Environmental sensing and power wiring
\end{minipage}
\caption{Enclosure CAD profile with nominal dimensions and implemented internal electronics. The profile provides an engineering size reference.}
\label{fig:artefact}
\end{figure}

Figure~\ref{fig:artefact} shows the enclosure profile and internal electronics.
The dimensioned profile and assembly document the implemented enclosure and
its nominal size; controlled thermal and mechanical tests will characterize
its response against real fruit.

The sensor inventory includes a Waveshare Environment Sensor HAT and successive
BME680/BME688-class environmental modules. The HAT integrates a BME280 and an
ICM20948 nine-axis inertial sensor \cite{waveshare2026environmenthat}; the later
BME688 module is designed as a BME680-compatible replacement
\cite{dfrobot2026bme688}. The streams contain temperature, relative humidity, gas resistance and inertial
channels. The accelerometer range is $\pm2g$; its approximately 10-second
recording cadence defines the sampled-motion resolution. Pressure fields are provisioned in the message schema
and were disabled in the analysed deployment configuration. The archived BME680 channel name is retained across the BME68x hardware
history.

\subsection{Acquisition, Persistence, and Communication}

The acquisition application is written in C\# and executes enabled sensor loops
as asynchronous tasks. Readings are timestamped in UTC and serialised as
length-delimited Protocol Buffer messages. Separate daily binary files are
maintained for each sensor. The local record is the recoverable scientific
source when the remote service is unreachable.

When database output is enabled, corresponding records are inserted into
sensor-specific collections through a MongoDB-compatible interface. Timeouts
prevent an unavailable network from blocking acquisition indefinitely, and
reconnection attempts are throttled. A hybrid strategy is important because
continuous streaming is neither required nor dependable throughout an orchard,
vehicle, packhouse, and cold room. The analysed environmental and inertial streams were sampled at approximately
10-second intervals; event-triggered high-rate acquisition is a future extension.

Analysis retains timestamps, source identity, sensor configuration, application
revision and available position and service metadata. Reconciliation separates
network interruptions from local acquisition gaps.

\subsection{Environmental Calibration}
\label{sec:calibration}

Temperature and relative humidity use a single-point calibration
against a supplied reference of 26$^{\circ}$C and 52\% RH. The first 360
observations per logged channel define the nominal first hour at the stated
10-second cadence; the calibration log records sample order. For raw
measurement $x_{s,j}$ and reference $r_x$, the unit-slope correction is
\begin{equation}
x^{\mathrm{corr}}_{s,j}=x_{s,j}+b_{s,x},\qquad
b_{s,x}=r_x-\overline{x}_s.
\end{equation}
Temperature offsets are $-5.795^{\circ}$C for BME280 and
$+2.482^{\circ}$C for BME680; RH offsets are $+20.728$ and $-3.116$
percentage points, respectively. Calculations use the full-precision
coefficients. The same logged-channel coefficients are applied throughout
the deployment summaries and figures, with raw values, calibration identity
and quality flags retained. The reference experiment defines the fitted
condition; field values outside the observed fitting ranges are flagged as
extrapolated, and corrected RH outside $[0,100]\%$ is retained without clipping.
Multi-condition, device-specific reference measurements extend this calibration
across the storage domain.

\subsection{Power as a Data-Quality Variable}

The platform used a 5000~mAh, 3.7~V lithium-polymer battery. It recorded the
complete nominal transport window, although depletion occurred during extended
operation. System load, overnight charging continuity and initial state of
charge are factors for controlled endurance testing. Subsequent adaptations
restricted processor demand, enabled Wi-Fi power saving, reduced sampling
demand and introduced experimental ESP32-C3-controlled switching.
Duty cycling includes orderly filesystem shutdown. Comparative tests record
battery, initial voltage, charging history, workload, firmware and duration.

\section{Field Findings and Design Learning}

\begin{figure}[t]
\centering
\begin{minipage}{0.48\textwidth}
  \centering
  \includegraphics[width=\linewidth,height=4.2cm,keepaspectratio]{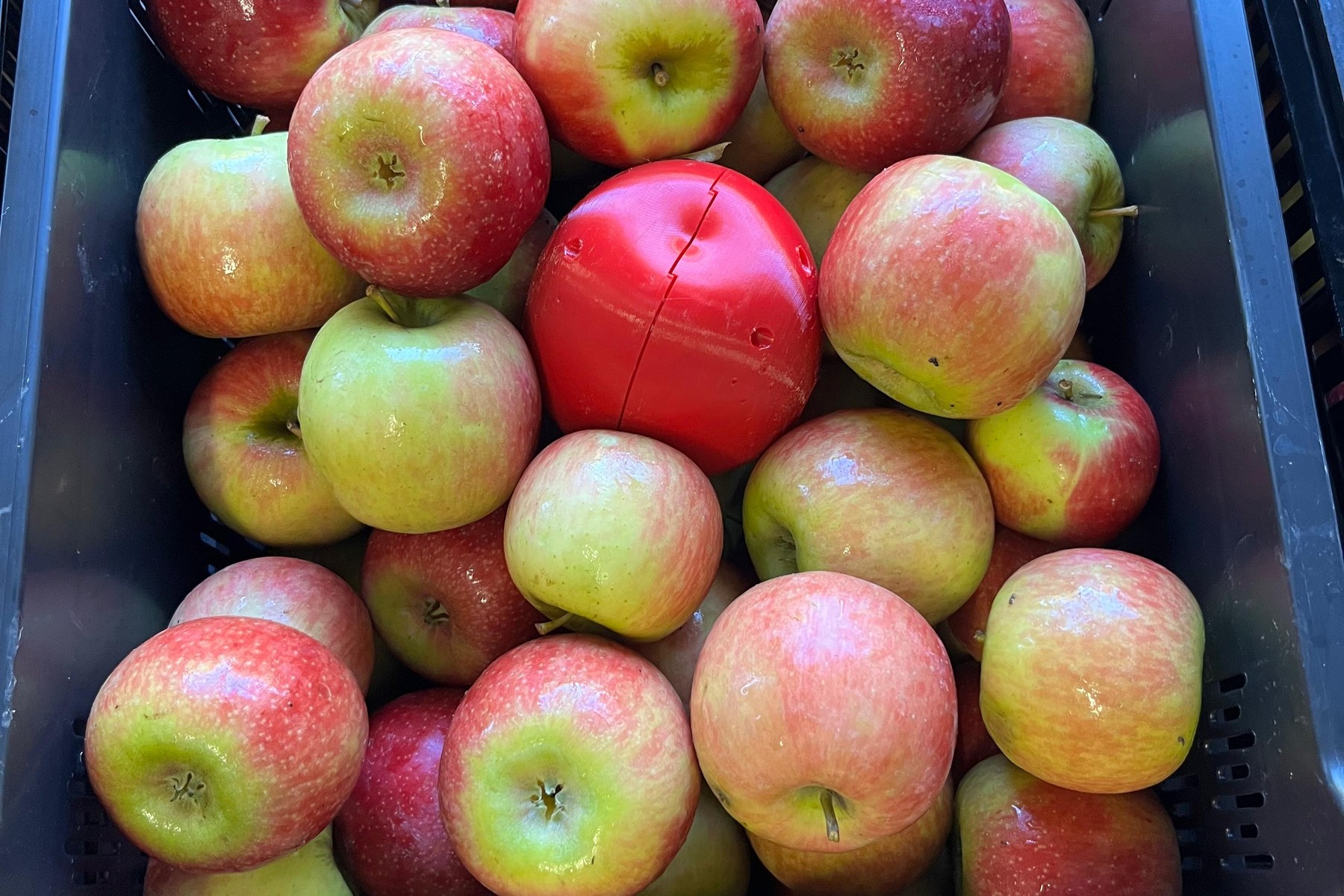}\par
  \small (a) Top-centre sensor placement
\end{minipage}\hfill
\begin{minipage}{0.48\textwidth}
  \centering
  \includegraphics[width=\linewidth,height=4.2cm,keepaspectratio,trim=250bp 50bp 520bp 400bp,clip]{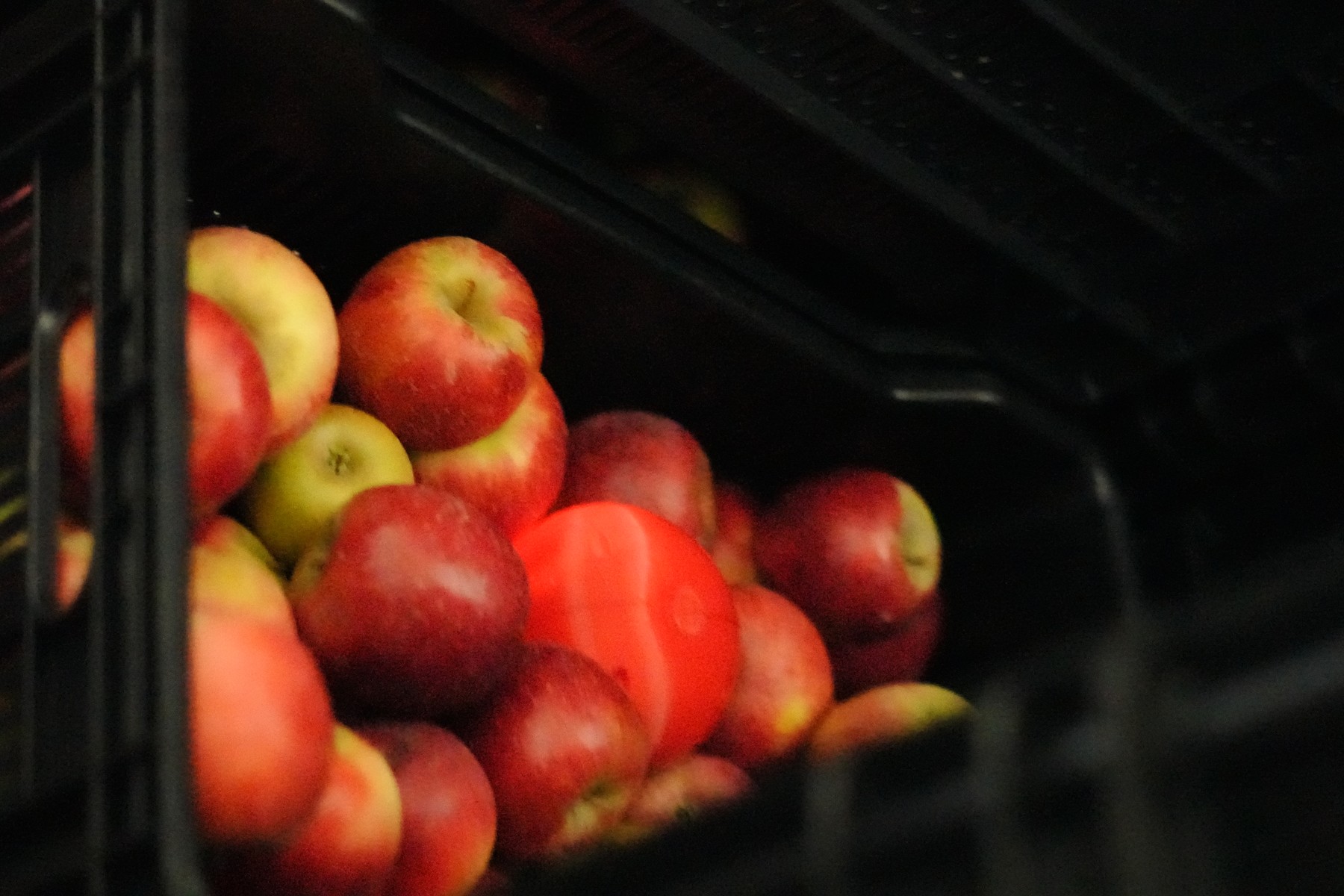}\par
  \small (b) Middle-centre sensor placement
\end{minipage}
\caption{Position-labelled smart apple placements among commercial fruit.}
\label{fig:field}
\end{figure}

Figure~\ref{fig:field} documents the actual top-centre and middle-centre sensor
placements among commercial apples. During deployment, the closed devices
travelled with the produce rather than being mounted on a vehicle or room wall.
Their records are therefore fruit-proximal, but each represents its selected
position rather than the complete batch.

The transport trial established insertion, loading, road movement and
vehicle-provided connectivity in commercial operation. Storage records extend
the evaluation to continuous and duty-cycled acquisition. Local and remote
records are reconciled by device, sensor and timestamp to distinguish network
outages from acquisition gaps. Battery-service events and operating windows
retain their own identities. The duty-cycled middle-centre record supplies
position context for the storage-temperature analysis.

\section{Quantitative Deployment Results}

The analysis uses 18 unique local binary files across four declared
windows. The decoder validates Protocol Buffer messages and records recovery
locations, accepted counts and source SHA-256 checksums. Timestamp sorting
precedes window selection. Coverage is the sum of adjacent positive intervals
of at most 60~s divided by the declared window duration; longer gaps retain
unobserved exposure. Source identities and per-window counts are verified
against the versioned deployment audit. Means and standard deviations summarize
the recorded observations within each window. Temperature and RH values below use
the calibration in Section~\ref{sec:calibration}; gas resistance and inertial
channels retain their recorded scale.

\subsection{Farm-to-Packhouse Exposure}

The nominal journey from 10:50 to 12:09 SAST on 25~May~2026 contains 470 BME280,
468 BME680, and 466 ICM20948 observations. Median sampling intervals were
10.069, 10.135, and 10.168~s, respectively, and every stream covered the complete
field-note window without an interval exceeding 60~s. Table~\ref{tab:transport}
summarises the fruit-proximal exposure measurements.

\begin{table}[h]
\caption{Descriptive results for the nominal 79-minute transport window;
temperature and RH include the single-point calibration.}
\label{tab:transport}
\centering
\small
\begin{tabularx}{\textwidth}{>{\raggedright\arraybackslash}p{1.55cm} Y >{\raggedleft\arraybackslash}p{0.75cm} >{\raggedleft\arraybackslash}p{1.0cm} >{\raggedleft\arraybackslash}p{1.65cm}}
\toprule
Stream & Variable (unit) & $n$ & Mean & Range \\
\midrule
BME280 & Temperature ($^{\circ}$C) & 470 & 18.24 & 16.88--21.38 \\
BME280 & Relative humidity (\%) & 470 & 64.35 & 61.52--66.59 \\
BME680 & Temperature ($^{\circ}$C) & 468 & 22.23 & 21.23--28.65 \\
BME680 & Relative humidity (\%) & 468 & 63.85 & 54.78--65.84 \\
BME680 & Gas resistance (k$\Omega$) & 468 & 11.22 & 8.00--12.55 \\
ICM20948 & Resultant g-force (g) & 466 & 1.013 & 0.453--1.577 \\
\bottomrule
\end{tabularx}

\end{table}

\begin{figure}[t]
\centering
\includegraphics[width=0.94\linewidth]{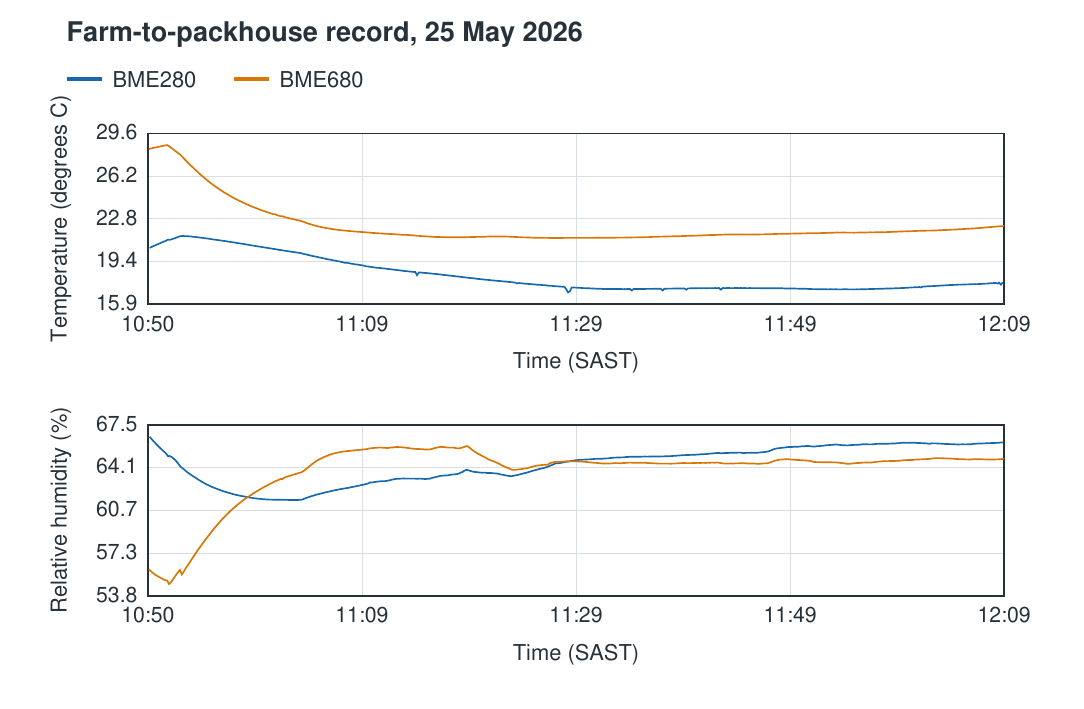}
\caption{Temperature and relative-humidity records during the nominal
farm-to-packhouse journey (SAST, UTC+2), with the single-point calibration applied.}
\label{fig:transport-results}
\end{figure}

Figure~\ref{fig:transport-results} shows the environmental transition. Both
temperature channels declined early and then stabilised, while their humidity
channels changed in opposing directions before reaching stable levels. The
shared timing records a common transition. Corrected BME680 mean temperature
is 3.99$^{\circ}$C above BME280, while their mean RH values differ by
0.50 percentage points. Resultant g-force averaged 1.013~g and reached
1.577~g, capturing the sampled mechanical profile
of the same journey. These approximately 10-second samples retain gravity in
the resultant and characterize sampled motion; brief shocks require higher-rate
acquisition.

\subsection{Cold-Environment Transition}

Device~1 supplied a shared continuous BME280/BME680 segment from approximately
11:27 to 22:13 SAST on 2~June~2026, a duration of 10.8~h. BME280 temperature
ranged from 1.85 to 13.92$^{\circ}$C and averaged 2.59$^{\circ}$C;
BME680 temperature ranged from 6.70 to 22.91$^{\circ}$C and averaged
7.49$^{\circ}$C. Both channels rose briefly near the start, then cooled
and remained relatively steady (Figure~\ref{fig:storage-temperature}a).
Mean corrected RH was 84.19\% and 87.28\%, respectively. The BME280
summary retains 119 values above 100\% RH with physical-bounds flags.
The trajectory demonstrates sustained acquisition during the transition
into cold storage.

\subsection{Additional Deployment Records and Acquisition Coverage}

Table~\ref{tab:cold-records} extends the Device~1 analysis with Pi1 and Pi2.
Pi1 spans 13:58 SAST on 5~June to 14:46 on 6~June and provides near-complete
coverage in all three streams. Pi2 spans 00:23 to 15:32 SAST on 5~June
(source files dated 4--5~June in UTC). Its enabled two-minute acquisition
period and shutdown configuration produce an intermittent record. A further
175.6-minute interruption contributes to its 27.3--27.5\% coverage. Cumulative
exposure features integrate observed intervals only. The records describe
different dates and operating configurations within the same cold room.

\begin{table}[t]
\caption{Storage windows in the evaluated cold room. Temperature and RH means
include the single-point calibration; coverage excludes gaps exceeding 60~s.}
\label{tab:cold-records}
\centering\small
\setlength{\tabcolsep}{3pt}
\begin{tabular}{llrrrrr}
\toprule
Archive & Stream & $n$ & \shortstack{Span\\(h)} & \shortstack{Coverage\\(\%)} & \shortstack{Mean $T$\\($^{\circ}$C)} & \shortstack{Mean RH\\(\%)} \\
\midrule
Device 1 & BME280 & 3,853 & 10.776 & 100.0 & 2.59 & 84.19 \\
Device 1 & BME680 & 3,825 & 10.776 & 100.0 & 7.49 & 87.28 \\
Device 1 & ICM20948 & 3,236 & 10.776 & 85.1 & -- & -- \\
Pi1 & BME280 & 8,878 & 24.802 & 100.0 & 1.90 & 75.33 \\
Pi1 & BME680 & 8,820 & 24.802 & 100.0 & 9.92 & 65.63 \\
Pi1 & ICM20948 & 8,764 & 24.802 & 100.0 & -- & -- \\
Pi2 & BME280 & 1,504 & 15.137 & 27.3 & 20.39 & 64.23 \\
Pi2 & BME680 & 1,502 & 15.137 & 27.5 & 29.79 & 41.15 \\
Pi2 & ICM20948 & 1,493 & 15.137 & 27.3 & -- & -- \\
\bottomrule
\end{tabular}

\end{table}

\subsection{Storage-Temperature Variation and Channel Response}

\begin{figure}[t]
\centering
\includegraphics[width=0.94\linewidth]{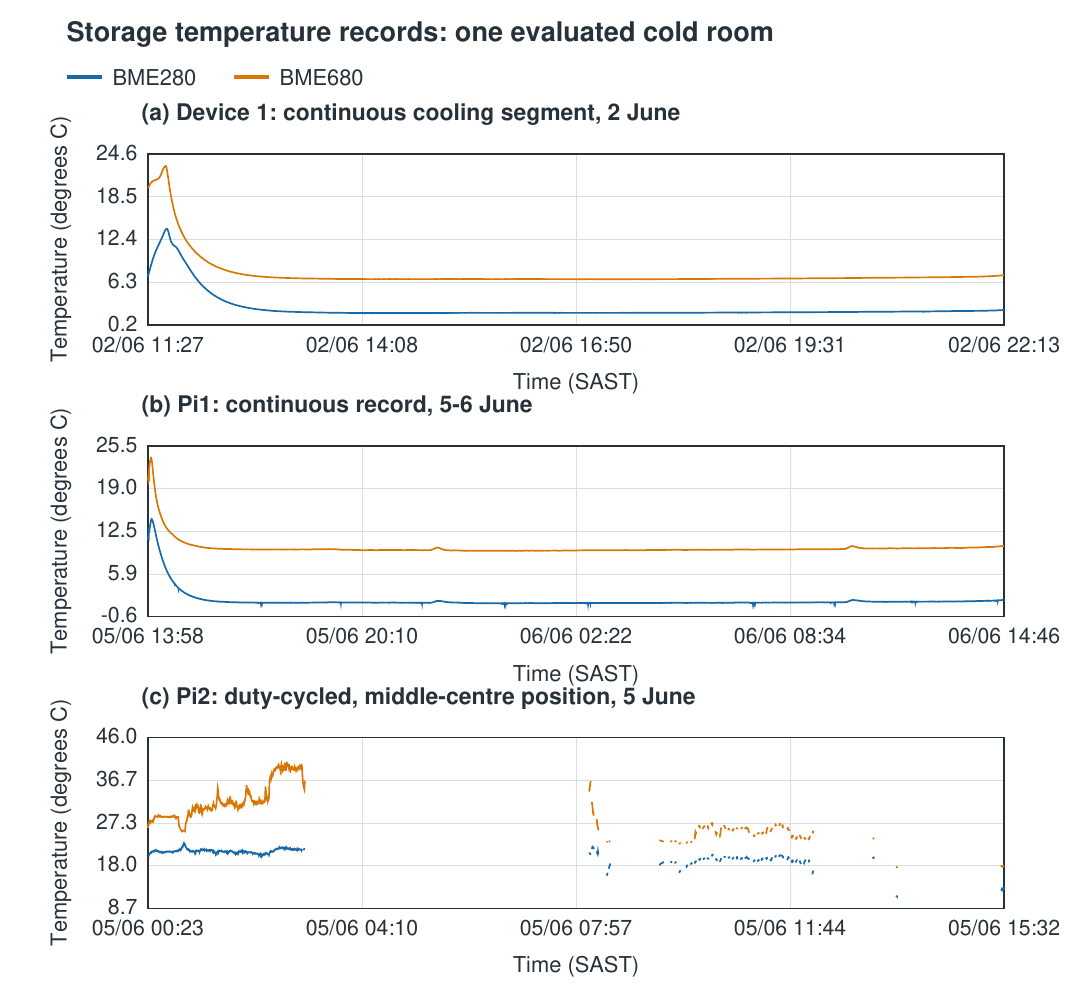}
\caption{Single-point-corrected temperature records from the evaluated cold
room (SAST, UTC+2). Panels retain their individual dates and time axes.
Lines break at gaps exceeding 60~s; Pi2 occupied a middle-centre position.}
\label{fig:storage-temperature}
\end{figure}

Figure~\ref{fig:storage-temperature} shows the corrected temperature histories.
After the initial cooling transition, Pi1 retains a relatively steady record
with short fluctuations. Its full-window BME280 and BME680 ranges are
1.23--14.32 and 9.45--23.67$^{\circ}$C, respectively. The duty-cycled Pi2,
located at middle centre, records a warmer and more variable history:
11.24--23.95$^{\circ}$C for BME280 and 17.66--43.41$^{\circ}$C for BME680,
with standard deviations of 1.55 and 5.02$^{\circ}$C. Its gaps remain visible
rather than being interpolated. These histories retain position, date and
operating mode as joint deployment context.

Corrected BME680 mean temperature exceeds BME280 by 4.91$^{\circ}$C in
Device~1, 8.02$^{\circ}$C in Pi1 and 9.40$^{\circ}$C in Pi2. The additive
calibration shifts channel levels while preserving within-channel variation.
Bosch identifies PCB temperature, self-heating and ambient temperature as
contributors to BME680 output \cite[Section~1.5]{bosch2024bme680}. Co-located
reference measurements across storage conditions will characterize channel
response, electronics heating and enclosure airflow. Gas resistance retains
its electrical-response interpretation pending condition- and gas-specific
calibration.

\section{The Model-Readiness Framework}

The field study motivates a gate between sensor deployment and predictive
modelling. Applied before model fitting, the gate defines the evidence required
for a meaningful numerical performance claim. Table~\ref{tab:gate} gives the six
criteria and their quality-assurance purpose.

\begin{table}[t]
\caption{Model-readiness gate for fruit-proximal shelf-life AI.}
\label{tab:gate}
\centering
\small
\begin{tabularx}{\textwidth}{>{\raggedright\arraybackslash}p{2.35cm} Y Y}
\toprule
Criterion & Required evidence & Quality-assurance purpose \\
\midrule
Defined outcome & Primary quality/marketability endpoint, method, threshold, and future storage condition & Gives shelf life a reproducible biological and operational definition. \\
Traceable linkage & Outcome linked to apple/sample group, batch, device, position, and exposure window & Aligns predictors and targets through a documented chain of custody. \\
Temporal integrity & Features use only measurements available at prediction time & Ensures that evaluation represents prospective prediction. \\
Independent units & Counts of apples, batches, and deployments distinguished from sensor rows & Provides an accurate effective sample size. \\
Technical quality & Calibration, clock, completeness, revision, and maintenance status documented & Separates environmental signal from instrument and operational effects. \\
Group-level validation & At least one usable independent group can be withheld & Measures transfer to a new batch or deployment. \\
\bottomrule
\end{tabularx}
\end{table}

The archive provides reproducible decoding, source provenance, verified
sampling windows and quantified continuity. Table~\ref{tab:gate} also requires
calibration, physical-device/position linkage, biological endpoints and usable
independent groups. Each is assessed separately before sensor-linked fitting.

\subsection{Outcome Definition and Exposure Linkage}

The proposed workflow uses a quantitative firmness endpoint and a complementary
probability of remaining acceptable through a requested horizon. Here,
\emph{quality} denotes measured attributes, \emph{acceptability} denotes passing
a declared criterion, and \emph{marketability} denotes the wider commercial
decision, including decay and appearance. \emph{Remaining shelf life} denotes
days from prediction time to loss of the selected acceptability criterion under
stated future conditions.

For the firmness workflow, loss occurs when measured flesh firmness $F_i$
reaches a documented limit $F_{\min}$ on the same instrument scale:
\begin{equation}
t_{F,i}=\inf\{\tau:F_i(\tau)\leq F_{\min}\},\qquad
RSL_i(t)=\max(0,t_{F,i}-t).
\end{equation}
Three published endpoint scenarios are retained: 55~N desired firmness
for Gala Schniga SchniCo Red under simulated shipping and 25$^{\circ}$C
shelf-life conditions, measured on peeled flesh using an 11-mm penetrometer
\cite{malachowska2023apple}; 53~N for `Luiza' storage-life assessment; and 62~N
for its market-delivery criterion \cite{argenta2022luiza}. Each scenario retains
its cultivar, treatment, protocol and decision purpose. Applying one requires
a compatible response scale and a recorded threshold choice before fitting.
Firmness-based remaining life answers a specific texture-quality question;
decay, colour and sensory rejection remain separately recorded outcomes.

Cao et al. provide a distinct sensory definition: individual weighted scores
below 60 indicate rejection, and the reported endpoint is when 25--50\% of
fruit are unacceptable \cite{cao2021royalgala}. This supports explicit endpoint
selection rather than treating every measured quality attribute as the target.
For a batch-level sensory model, one rejection fraction must be fixed in advance.

Periodic assessments bracket a threshold crossing between the last acceptable
and first unacceptable visit. The target is interval-censored, or uses a
predeclared interpolation rule with the visit interval retained as uncertainty.
Fruit still acceptable at the last visit contribute right-censored follow-up.
The supplied laboratory ``Shelf life (d)'' field denotes time under simulated
retail conditions; the final visit day is not a failure label. Each observation
must retain cultivar, batch, method, units, replicate and assessment time and be
linked to the relevant device and exposure history. Destructive firmness tests
use separate fruit at each visit. Features at prediction time $t$ use only
measurements recorded on or before $t$.

\subsection{Quality Assurance and Feature Construction}

Processing begins with an immutable manifest of raw local and remote files,
checksums, device identifiers, record counts, and configuration versions.
Quality checks identify duplicates, non-monotonic clocks, range exceptions,
long constant runs, acquisition intervals, and revision changes. Expected counts
are calculated within verified operating windows; documented maintenance is
reported as a separate deployment event. Any interpolation used for
visualisation is declared and limited to scientifically justified short
intervals.

Environmental streams are aligned no finer than the slowest relevant sampling
rate. Candidate thermal features include elapsed time, mean and maximum
temperature, variability, cooling or warming rate, cumulative degree-hours
outside a justified band, excursion count, maximum excursion duration, and
recovery time. Humidity features include mean, variability, and time outside a
justified range. Resultant g-force is calculated from the three recorded
acceleration axes in g:
\begin{equation}
a_m=\sqrt{a_x^2+a_y^2+a_z^2}.
\end{equation}
Candidate mechanical features then include peak magnitude, event count above a
calibrated threshold, jerk, duration, and stage-specific vibration energy. Gas
resistance is used only when operating mode, revision, and calibration justify
a biological interpretation.

Features are calculated by post-harvest stage before aggregation across the
exposure history. Availability indicators retain information about power,
connectivity, and maintenance events. Observed values remain unchanged, and any
declared preprocessing, scaling, imputation, or feature selection is estimated
within the training folds only.

\subsection{Leakage-Resistant Evaluation}
\label{sec:predictive-evaluation}

The independent unit is the entity represented by the target: an apple,
quality-assessment group, batch, or deployment. All rows belonging to the same
unit remain in one partition, and grouped splitting accounts for the shared
exposure history and outcome of temporally adjacent measurements. Where
sufficient groups exist, one or more complete groups form a final test set and
the remainder support grouped cross-validation. Where only leave-one-group-out
validation is feasible, variability across held-out groups is reported and no
single favourable fold is selected as the headline result.

Once assessment intervals supply the declared endpoint, machine-learning
predictions will be compared with its laboratory-derived remaining-life target
in days, retaining censoring where applicable. Two predictive baselines test
incremental value: a static estimate based on elapsed time and declared nominal
life, and a temperature-only estimate based on cumulative time--temperature
exposure. Candidate algorithms will progress from linear and regularised regression
to support-vector regression and tree ensembles as the number and range of
independent groups support additional complexity.

For observed or predeclared point-valued remaining-life targets, mean absolute
error (MAE) expresses prediction error in days:
\begin{equation}
\mathrm{MAE}=\frac{1}{n}\sum_{i=1}^{n}|\widehat{RSL}_i-RSL_i|.
\end{equation}
Root mean square error indicates sensitivity to large errors, while mean signed
error exposes systematic optimism or conservatism. For threshold classification,
sensitivity, specificity, precision, and F1-score are reported with the class
distribution. Overestimation of remaining life to the declared endpoint is analysed
separately because its consequence differs from conservative underestimation.

A candidate is selected when it improves meaningfully on both baselines for
unseen groups, uses information available at prediction time, and has uncertainty
compatible with the intended decision. Model complexity is proportional to the
incremental predictive value. Interpretation uses coefficients or training-safe
feature importance to examine responses to temperature, humidity, elapsed time,
and mechanical events; these are reported as predictive associations.

\section{Discussion}

\subsection{Contribution and Evaluated Scope}

The study establishes a serviceable apple-shaped instrument, recoverable field
logging, and quantitative acquisition evidence from commercial operations.
The 79-minute journey provides a complete short transport segment. Device~1
and Pi1 provide sustained cooling and storage records, while Pi2 quantifies the
coverage consequence of intermittent acquisition. Their analytical value is
in the documented duration, channel response and missingness structure.

The framework integrates these engineering findings with a supervised-learning
data contract: defined endpoint, linked history, calibrated channels and
independent evaluation groups. Sampling density determines temporal resolution;
biological and deployment replication determine the scope of prediction.
The contribution is the traceable connection between these requirements and
observed field-data quality. Predictive performance belongs to the subsequent
linked-outcome evaluation specified in Section~\ref{sec:predictive-evaluation}.

\subsection{Next Evaluation and Practical Use}

Current modelling work includes implemented long short-term memory (LSTM)
and gated recurrent unit (GRU) encoders for ordered temperature and
relative-humidity histories. Observation masks and elapsed-time inputs retain
missingness and irregular acquisition intervals. The prediction workflow
combines the history representation with a requested horizon in days and
declared future storage conditions to estimate acceptability probability.
Study-specific fitting and evaluation are being prepared by linking identified
sensor histories to compatible laboratory outcomes and follow-up intervals.
The planned comparison will assess LSTM/GRU candidates and feature-based models
against static and temperature-only baselines on held-out groups, following
Section~\ref{sec:predictive-evaluation}. Preprocessing is fitted on training
groups, and validation groups guide model selection. Complementary firmness predictions
will be assessed against laboratory observations. Calibration checks cover the
storage temperature/RH domain, enclosure response and hardware revisions;
censoring retains follow-up that ends before the declared endpoint.

After predictive evaluation, possible uses include prioritising inspection,
reviewing cooling after an excursion and allocating stock by estimated remaining
life. Each use requires an action threshold, responsible actor, response window
and acceptable error rate. The locally serviceable, store-and-forward design
addresses intermittent connectivity in Southern African supply chains.
Sustainability assessment will relate resulting operational benefits to power,
maintenance and instrument costs.

\section{Conclusion}

This paper presented a smart-apple platform and a framework for preparing
fruit-proximal field histories for shelf-life AI. Reproducible analysis of
18 source files confirms continuous acquisition across a nominal 79-minute
journey and substantial storage records, including 24.8~h of near-complete
Pi1 acquisition and a quantified duty-cycled Pi2 record. Channel-specific
measurements, gap-aware exposure accounting and source provenance make the
engineering evidence auditable. The defined firmness endpoint and six-point
readiness gate specify the remaining linkage, calibration and group-level
comparison required for biological prediction.

\noindent\begin{minipage}{\textwidth}
\begin{credits}
\subsubsection{\ackname}
This work is based on research supported in part by the National Research
Foundation of South Africa (Ref. No. SRUG22051310444). The opinions, findings,
conclusions, or recommendations expressed are those of the author(s) alone,
and the NRF accepts no liability whatsoever in this regard.

This study was funded within the framework of the UKUDLA project, which is
funded by the Federal Foreign Office (AA), the Federal Ministry of Research,
Technology and Space (BMFTR), the Federal Ministry of Agriculture, Food and
Regional Identity (BMLEH/BLE), and the German Academic Exchange Service (DAAD).

\subsubsection{\discintname}
The authors declare that they have no competing interests relevant to the
content of this article.
\end{credits}
\end{minipage}

\clearpage
\bibliographystyle{splncs04}
\bibliography{references}

\end{document}